\documentclass[aps,prx,twocolumn,superscriptaddress,longbibliography,floatfix,nofootinbib]{revtex4-2}
\usepackage{etoolbox}
\usepackage{xcolor}
\definecolor{revisiongreen}{RGB}{0,128,64}
\definecolor{revisionblue}{RGB}{0,0,205}

\usepackage[T1]{fontenc}

\usepackage{amsmath}
\usepackage{amssymb}
\usepackage{graphicx}
\usepackage{times}

\usepackage{booktabs}

\usepackage{bm}
\usepackage[none]{hyphenat}
\usepackage{tabularx}
\makeatletter\providecommand\href@noop[0]{\@secondoftwo}\makeatother

\usepackage{hyperref}
\hypersetup{
    colorlinks=true,
    citecolor=orange,   
    urlcolor=blue,
    linkcolor=blue,
    filecolor=magenta,      
    urlcolor=cyan,
    breaklinks=false     
}

\begin{document}

\title{Lithium-induced layer sliding and vibrational contributions to the intercalation voltage of graphite}

\author{Hossein Vahid}
\email{Contact author: vahid@ipfdd.de}
\affiliation{Bereich Theorie der Polymere, Leibniz-Institut f\"ur Polymerforschung Dresden, 01069 Dresden, Germany}
\author{Ismaeil Abdolhosseini~Sarsari}
\affiliation{Department of Physics, Isfahan University of Technology, Isfahan, 84156-83111, Iran}
\author{Abhinav Sharma}
\affiliation{Institut f{\"u}r Physik, Universit{\"a}t Augsburg, 86159 Augsburg, Germany}
\author{Mikko Karttunen}
\affiliation{European Laboratory for Learning and Intelligent Systems (ELLIS) Institute, Maarintie 8, 02150 Espoo, Finland}
\affiliation{Department of Technical Physics, University of Eastern Finland, P.O. Box 1627, FI-70211 Kuopio, Finland}
\author{Tapio Ala-Nissila}
\affiliation{MSP Group, Department of Applied Physics, Aalto University, P.O. Box 15600, FI-00076 Aalto, Espoo, Finland}
\affiliation{Interdisciplinary Centre for Mathematical Modelling and Department of Mathematical Sciences, Loughborough University, Loughborough, Leicestershire LE11 3TU, United Kingdom}
\author{Arsalan Hashemi}
\affiliation{European Laboratory for Learning and Intelligent Systems (ELLIS) Institute, Maarintie 8, 02150 Espoo, Finland}
\affiliation{Department of Technical Physics, University of Eastern Finland, P.O. Box 1627, FI-70211 Kuopio, Finland}
\date{\today}

\begin{abstract}
Graphite is the standard anode of Li-ion batteries, and its potential against Li metal helps determine the energy that a cell delivers per unit charge.
Quantum-mechanical predictions of this potential mostly rest on static energies of pristine, rigidly stacked crystals.
Here, we go beyond these three restrictions with molecular dynamics and free-energy calculations driven by a MACE potential trained on dispersion-corrected density functional theory data.
To make these calculations affordable, we interface MACE with the GPUMD code and accelerate its calculator in the Atomic Simulation Environment.
At 300~K, the quantum vibrational correction raises the average voltage between graphite and LiC$_6$ by 36~mV.
Anharmonicity changes the harmonic estimate by only 3~mV.
The resulting voltage of 116~mV is about 40~mV below measured averages, and the Li-metal reference energy is the largest source of uncertainty in this comparison.
Independent of this reference, each additional carbon monovacancy per 1000 carbon sites raises the average voltage by about 16~mV, whereas the same fraction of carbon sites in divacancies or Stone--Wales defects shifts it by less than half.
When Li is distributed uniformly among the interlayer galleries, the crossover from AB to AA stacking occurs between $x=6/36$ and $7/36$ in Li$_x$C$_6$ at 300~K and shifts to higher Li content as temperature increases.
For a Li atom, the migration barrier is 0.49~eV between AA-stacked sheets and 0.14~eV between AB-stacked sheets, so Li stabilizes the stacking with the higher barrier.
\end{abstract}
\raggedbottom
\maketitle


\section{Introduction}
\label{sec:intro}
Graphite is widely used as an anode material in lithium-ion batteries because of its low cost, high electrical conductivity, relatively high theoretical capacity, structural stability, and low operating potential~\cite{Li2019Review, Asenbauer2020}.
During charging, Li ions enter the galleries, the van der Waals gaps between adjacent graphene sheets, and leave them during discharge.
However, the stacking order changes with increasing Li loading, from AB in pristine graphite~\cite{Dresselhaus1981,Persson2010Thermo} to AA in LiC$_6$~\cite{Ohzuku1993, LiSu2019}.
Understanding how these stacking transitions occur and how they affect the (electro-)chemical behavior of graphite anodes can guide efforts to improve battery performance.

Experiments and simulations indicate that Li distribution and stacking order are coupled during intercalation~\cite{Astles2024, Park2024, Kim2026}, and that both affect Li transport~\cite{Krishnan2013, Takahara2021, Cheng2025}.
Magnetotransport measurements on bilayer graphene revealed four intercalation stages and, in combination with density functional theory (DFT) calculations, indicated that AB stacking remains stable only at low loading~\cite{Astles2024}.
Optical scattering microscopy showed that Li enters graphite in short, rapid episodes that are linked across nearby regions~\cite{Han2026}.
Cryogenic transmission electron microscopy revealed nanoscale domains and dislocations, attributed to local sheet deformation from uneven Li occupation~\cite{Weng2023}.
In kinetic Monte Carlo and phase-field simulations, Li-rich regions reorganize during intercalation~\cite{Krishnan2013, Chandesris2019}.
Replica-exchange molecular dynamics (MD) linked Li clustering to local changes in the stacking order~\cite{Park2024}.
These structural rearrangements are closely coupled to Li transport, as electrochemical permeation measurements indicate rapid Li diffusion through the galleries~\cite{Persson2010Diffusion}.
DFT calculations also demonstrated that the migration barrier depends sensitively on the local stacking arrangement~\cite{Persson2010Thermo, Takahara2021}.
Together, these findings motivate simulations that track Li motion and layer sliding under conditions that more realistically account for thermal effects and lattice defects.

Sampling Li arrangements and sheet sliding at finite temperature requires DFT accuracy, but DFT calculations are too costly for it.
Yet, its description of electronic structure provides the foundation needed to understand the electrochemical processes that govern battery operation.
Machine-learned interatomic potentials (MLIPs) are trained on DFT data and reproduce the DFT potential energy surfaces at a fraction of the cost.
MD simulations driven by an MLIP can therefore complement \emph{operando} experiments at the atomic scale~\cite{Babar2021, Yang2023}.
Such simulations described Li in disordered carbon~\cite{Fujikake2018} and linked the Li diffusivity to the intercalation stage~\cite{Cheng2025}.
Related machine-learned models connected the Li migration barrier to the stacking order~\cite{Panosetti2021, Annies2021}.
A search over Li arrangements showed that the stacking order changes as Li orders in the galleries~\cite{Kim2026}.
In charge--discharge cycling simulations, sheet sliding, stacking faults, and carbon vacancies altered Li transport~\cite{Wang2026}.
Although these studies link Li ordering and transport to graphite stacking, it remains unclear how temperature shifts the Li content at which AA stacking becomes favored over AB.

Configurational and vibrational entropy both contribute to the free energy of lithiated graphite and therefore to its phase stability and intercalation voltage at a finite temperature~\cite{Haruyama2021}.
Open-circuit voltages measured at several temperatures show that the entropy of Li intercalation is positive at low Li loading, where configurational entropy dominates~\cite{Reynier2003,Reynier2004}.
At higher loading, it becomes negative, which is attributed to Li vibrations~\cite{Reynier2003,Reynier2004}.
Out-of-plane Li vibrations in the galleries are stiffer than those of Li metal~\cite{Moreh1991prb,Reynier2003,Hazrati2014}, which lowers vibrational entropy.
Earlier entropy calculations used the harmonic approximation~\cite{Hazrati2014,Haruyama2021}, whereas \emph{ab initio} MD linked the stage dependence of Li entropy to Li-ion dynamics~\cite {jamnuch2023electronic}.
It is yet unclear how well the harmonic approximation describes the entropy change upon intercalation.

Here we address three open questions in the thermodynamics of Li intercalation into graphite.
First, we determine how the stacking transition depends on temperature and Li loading. Second, we quantify how much vibrational entropy contributes to the intercalation free energy and voltage.
Third, we determine how lattice defects change Li intercalation.
All three questions are investigated with MD simulations driven by a MACE potential~\cite{Batatia2022,Kovacs2023}.
To accelerate the MD simulations, we interface MACE with the GPUMD code~\cite{Fan2017,Xu2025GPUMD4} and optimize its interface to ASE~\cite{ASE2017}.

\section{Computational Framework}
\label{sec:methods}
%
\subsection{Electronic-structure calculations}
\label{subsec:dft_cals}
Reference energies, atomic forces, and stress tensors are calculated using spin-polarized DFT as implemented in the Vienna \textit{ab initio} Simulation Package (VASP)~\cite{Kresse1996}.
Electron--ion interactions are described using the projector augmented-wave (PAW) method~\cite{Blochl1994}, with the Li 1$s$ electrons treated as valence electrons.
The Perdew--Burke--Ernzerhof (PBE) exchange--correlation functional~\cite{PBE1996} is used with the D3 dispersion correction and Becke--Johnson damping~\cite{Grimme2010,Grimme2011}.
Without a dispersion correction, PBE overestimates the interlayer distance of graphite~\cite{Thinius2014,Lenchuk2019}.
With the D3 correction, the lattice parameters and the interlayer binding energy of graphite agree with experiment~\cite{Lenchuk2019}.
The plane-wave energy cutoff is set to 700~eV, and the Brillouin zone is sampled with a $k$-point spacing of 0.2~\AA$^{-1}$.
Electronic occupations are determined using Gaussian smearing with a width of 0.04~eV, and the electronic energy convergence threshold is set to $10^{-6}$~eV.

\subsection{Dataset generation and partitioning}
\label{subsect:dataset}

\begin{figure*}[!t]
    \centering
    \includegraphics[width=0.995\linewidth]{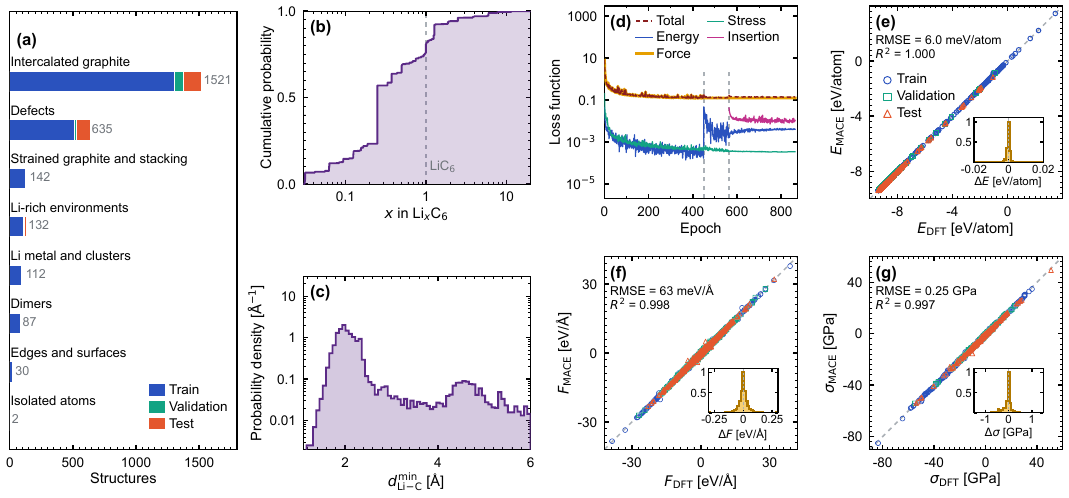}
    \caption{\textbf{Dataset coverage and MACE prediction accuracy.}
    (a) Configuration counts by structural family and splits; numbers give family totals.
    (b) Cumulative distribution of the composition $x$ in Li$_x$C$_6$ ($x=6N_{\rm Li}/N_{\rm C}$) of the structures containing carbon and lithium; the vertical dashed line marks LiC$_6$.
    Values above $x=2.5$ belong to Li--C dimers and Li-rich structures.
    (c) Distribution of Li distance to its nearest carbon neighbor.
    (d) Validation loss and estimated energy, force, stress, and insertion energy contributions, obtained by allocating the logged total in proportion to the weighted squared validation errors.
    Vertical lines mark the increase in energy weight at epoch 450 and the addition of the Li-insertion term at epoch 564.
    These changes in the loss function produce the steps in the plotted energy contribution.
    (e--g) MACE versus DFT energies per atom, force, and stress components.
    Dashed diagonals indicate equality; insets show test-error distributions ($\text{MACE}-\text{DFT}$), normalized to their highest bin, and reported RMSE and $R^2$ values refer to the test set.
    }
    \label{fig:mace_dataset_training_accuracy}
\end{figure*}
The dataset contains pristine and defective graphite at varying Li content, generated by iterative active learning at 300--2000~K.
For Li-intercalated graphite, the composition Li$_x$C$_6$ spans $0 \leq x \leq 2.5$, where $x=6N_{\rm Li}/N_{\rm C}$ is the number of Li atoms per six C atoms, and $N_{\rm Li}$ and $N_{\rm C}$ are the numbers of Li and C atoms.
We call $x$ the Li loading.
Over-lithiated configurations are included to broaden the sampled configuration space, without assuming that these configurations are thermodynamically stable.

Further structures diversify the local atomic environments. They comprise Li-rich structures, bulk Li (bcc, fcc, and hcp), larger Li clusters, C impurities in Li-rich environments, isolated Li and C atoms, and dimers with separations of 1.0--6.0~\AA.
The carbon structures include graphene nanoribbons with zigzag and armchair edges, strained graphite, and graphite slabs that expose basal planes.
Monovacancies (V$_{\text{C}}$), divacancies (V$_{\text{2C}}$), trivacancies (V$_{\text{3C}}$), Stone--Wales (SW) defects, and C adatoms introduce undercoordinated atoms, non-hexagonal rings (carbon rings with five, seven, or more atoms), and local strain into the training set.

Figure~\ref{fig:mace_dataset_training_accuracy}(a--c) shows the structural families and their split, the Li loading of all structures that contain C and Li, and the distance from each Li atom to its nearest C atom.
Loadings above 2.5 correspond to Li--C dimers and Li-rich structures on graphene or graphite.
These Li--C distances reach down to 1.17~\AA; those below 1.6~\AA\ occur mainly in high-temperature intercalated configurations and provide reference data for the short-range repulsion.
Distances above 4~\AA\ occur only in Li-rich environments, in which Li is coordinated mainly by other Li atoms.

The dataset also includes Li-graphite intercalation compounds with strain both within and perpendicular to the sheets, random atomic displacements, and shifts from AA to AB stacking.
It further contains images of Li hops between neighboring sites in cells of 96 C atoms. They include a single Li-atom hop in an AA-stacked gallery and hops into vacant sites in LiC$_{12}$ and LiC$_6$.
Graphite supercells of 96--216 C atoms with one to four inserted Li atoms are included together with their Li-free hosts.
Dimers and the two isolated atoms are included in the training set.
The other configurations are randomly split within each structural family, with target shares of 85\% for training, 10\% for testing, and 5\% for validation.
Of the 2661 configurations, 2262 are in the training set, 292 in the test set, and 107 in the validation set.

\subsection{MACE representation and optimization}
\label{subsect:mace}

The MACE model is trained with two interaction layers, a radial cutoff of 6.0~\AA, a correlation order of three, and spherical harmonics up to degree three.
The hidden representation has 64 scalar and 64 vector channels.
We train in double precision with batches of four configurations.
In the first stage, the learning rate is $5 \times 10^{-3}$, and the energy, force, and stress terms of the loss function have weights of 10, 100, and 1000.
From epoch 450, the energy weight is 1000, the learning rate is $10^{-3}$, and stochastic weight averaging is applied.
This run ends after 600 epochs; its model with the lowest validation loss, at epoch 563, starts the last stage.

Training continues for 300 epochs with the same energy, force, and stress weights and a learning rate of $10^{-4}$.
An additional loss term for the Li insertion energy has a weight of 10.
For each matched pair comprising a Li-free graphite host and the corresponding structure containing $n=1$--$4$ inserted Li atoms, the insertion energy per Li atom is defined as
\begin{equation}
\Delta E_{\rm ins}=\frac{E({\rm host}+n{\rm Li})-E({\rm host})}{n}-\mu_{\rm Li},
\label{eq:insertion_energy}
\end{equation}
where $E({\rm host}+n{\rm Li})$ and $E({\rm host})$ are the total energies of the Li-containing and Li-free structures, respectively. The reference chemical potential $\mu_{\rm Li}$ is taken as the energy per atom of bulk fcc Li.
Both DFT and the MACE potential predict a lower static energy for fcc Li than for bcc Li, by 6.0 and 4.0~meV per atom, respectively.
Where the choice of reference matters, we also give results against bcc Li.

Of the 84 matched pairs, 72 are in the training set, 4 in the validation set, and 8 in the test set.
The insertion term weighs the small energy difference between a Li-containing configuration and its Li-free host.
In a large supercell, this difference contributes little to a conventional per-atom energy loss.
The final potential is the model with the lowest validation loss of the last stage, at epoch 682 counted from the start of training.

The model contains the Ziegler--Biersack--Littmark pair repulsion and the Agnesi distance transformation of MACE~\cite{Batatia2025Foundation}, so the simulations need no additional short-range repulsive potential.
Because the potential model is fitted to dispersion-corrected DFT energies and forces, no separate dispersion correction is applied in the MACE-based simulations.

Figure~\ref{fig:mace_dataset_training_accuracy}(d--g) shows training convergence and the final potential accuracy.
The higher energy weight in the second stage reduces the validation energy error from 9.4 to 2.6~meV/atom.
The force error rises slightly, from 70.6 to 71.7~meV/\AA, and the stress error stays at 0.21~GPa.
The insertion term then lowers the validation insertion-energy error from 96 to 29~meV per Li atom.
The final model has validation errors of 3.8~meV/atom in the energy, 72.2~meV/\AA\ in the forces, and 0.19~GPa in the stress.
On the held-out test set, the errors are 6.0~meV/atom, 63~meV/\AA, and 0.25~GPa (Fig.~\ref{fig:mace_dataset_training_accuracy}(e--g)).
\begin{figure*}[!t]
\centering
\includegraphics[width=0.85\linewidth]{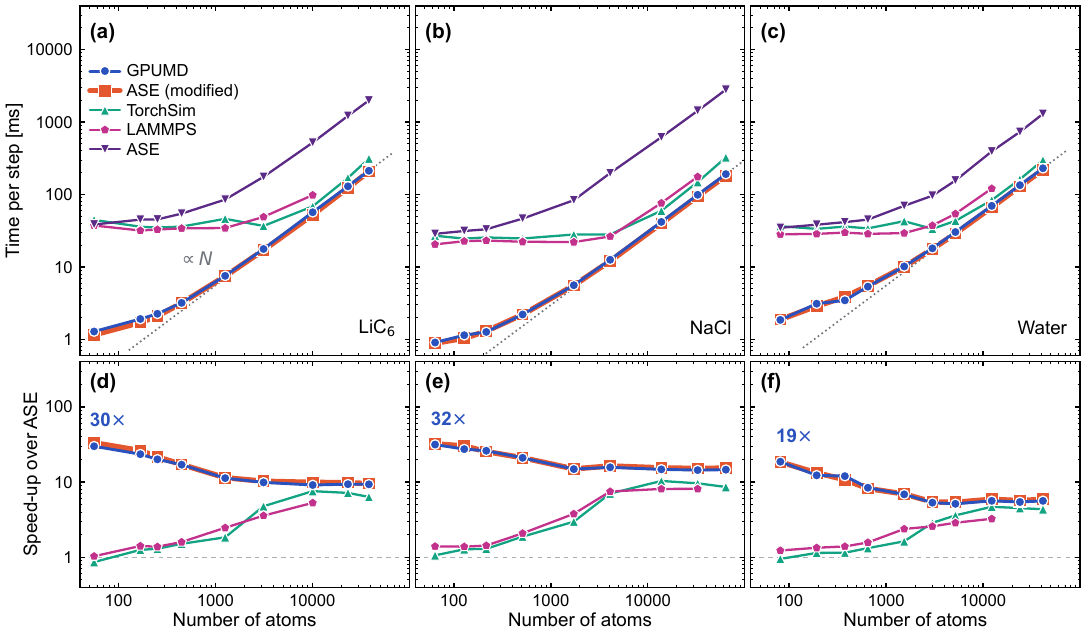}
\caption{\textbf{MACE-MD performance on one NVIDIA GH200 GPU.} Columns show
(a,d) stage-I LiC$_6$ (56--38,304 atoms; the present model, 6~\AA\ cutoff),
(b,e) NaCl (64--64,000 atoms; SuperSalt~\cite{Shen2025SuperSalt}, 8~\AA\ cutoff), and
(c,f) water (81--41,472 atoms; MACE-OFF23 medium~\cite{Kovacs2025MACEOFF}, 5~\AA\ cutoff).
All curves use double precision and cuEquivariance.
(a--c) Median time per step over three blocks after 20 warm-up steps; setup and compilation are excluded.
Dotted lines indicate proportionality to atom count $N$.
(d--f) Speed-up, defined as the conventional ASE time divided by the time for each implementation at the same size.
Dashed lines mark unity; annotations give the largest GPUMD speed-up.
GPUMD (circles) and modified ASE (squares) share the compiled GPU backend and the same neighbor list.
TorchSim, LAMMPS, and the standard ASE calculator provide comparisons.
Runs use identical initial coordinates and 300~K velocities, $NVE$ integration, and timesteps of 1~fs (LiC$_6$, NaCl) or 0.5~fs (water).
Curves contain completed runs only; LAMMPS exceeds available memory at the next larger sizes.
The 41,472-atom water runs with the shared backend use PyTorch's expandable-segments allocator.
}
\label{fig:md_speed}
\end{figure*}
%

\subsection{Molecular dynamics simulations}
\label{sec:md_cals}

We run MD simulations with codes that share one MACE force backend.
GPUMD runs simulations of graphite stacking at zero pressure, and ASE runs constrained migration paths and solid-state free-energy calculations.
Ensembles, time steps, constraints, and sampling intervals are given with each calculation.

The speed of the shared backend is also compared with LAMMPS~\cite{Thompson2022}, TorchSim~\cite{TorchSim2025}, and the standard ASE calculator.
All benchmarks run on a single NVIDIA GH200 GPU of the Roihu supercomputer at CSC---IT Center for Science, Finland.
After 20 warm-up steps, we time three blocks of 20--200 MD steps each.
Within this range, the block length is chosen so that a block contains about $10^5$ atom-steps (number of atoms $\times$ number of MD steps).
The reported time per step is the median wall-clock time over the three blocks, with the GPU synchronized at each block boundary.
Model loading, compilation, and the initial graph capture (Sec.~\ref{sec:mace_interface}) are excluded.
For each system, all codes run the same MACE model in double precision with cuEquivariance~\cite{cuEquivariance}.

\subsection{MACE-MD package interface}
\label{sec:mace_interface}

In the standard ASE route, every MD step passes through Python and copies positions, forces, and cell data between host and GPU memory. For model systems of a few hundred to a few thousand atoms, this overhead, not the model, dominates the time per step (Fig.~\ref{fig:md_speed}(a--c)).
GPUMD avoids these transfers because it keeps the entire MD state on the GPU. It also provides the integrators and zero-pressure barostats that our simulations need~\cite{Xu2025GPUMD4}.
However, it evaluates only its own potential forms and has no interface to MACE.
Our simulations need many long trajectories of such medium-sized systems.
We therefore develop a GPU-based MACE backend for two codes.
Both interfaces are openly available~\cite{maceGPUMDinterface,maceASEgpu}.
GPUMD runs long, unbiased trajectories, whereas a modified ASE calculator retains Python's flexibility for constrained and switching simulations.

Both codes call the same Python backend for the forces.
Atomic coordinates, model parameters, and neighbor-list buffers stay in GPU memory, which minimizes data transfers between host and device.
A Verlet neighbor list with a skin distance of 0.2~\AA\ is rebuilt when the largest atomic displacement since the last build exceeds half the skin distance.
The neighbor list is padded to a fixed edge capacity, so the force evaluation can be compiled and captured as a CUDA graph.
Later MD steps replay the captured graph, which is recaptured only when the edge capacity changes.
In the benchmarks, the neighbor lists are built with the cell-list implementation of the NVIDIA ALCHEMI Toolkit-Ops~\cite{nvalchemiops}, whose GPU kernels are written in NVIDIA Warp~\cite{Macklin2022Warp}.

Forces and virials are computed from the derivatives of the potential energy with respect to the interatomic edge vectors and accumulated into the host integrator arrays.
GPUMD uses its own integrators, whereas the modified ASE code provides an ASE-compatible calculator and a GPU-based velocity-Verlet integrator.
After the model is converted to the accelerated representation, its parameters are fixed, and the compiled function returns only the energy and the edge forces.
MD does not require higher derivatives, so its computational graph is not stored, saving memory.
The implementation thus changes how the model is executed and how data are transferred, whereas the fitted MACE model is unchanged.

The shared backend offers the largest gains over the conventional ASE version for small systems (Fig.~\ref{fig:md_speed}(d--f)).
There, repeated kernel launches and data handling take a large share of the ASE time, and GPUMD is about 30, 32, and 19 times faster for the smallest LiC$_6$, NaCl, and water model systems.
GPUMD and the modified ASE code use the same force backend and give nearly the same timings, so the choice of host integrator contributes little to the cost.

In larger supercells, the MACE model spends most of the time per step calculating energy and forces.
The overhead that the shared backend removes then matters less, and the speed-up decreases.
Over the sizes shown, GPUMD remains 9--30 times faster for LiC$_6$, 14--32 times for NaCl, and 5--19 times for water.
At large sizes, the time per step approaches proportionality to the number of atoms, as expected for a local model at fixed density.
The three systems use different MACE models and cutoffs, so their absolute timings do not compare chemical complexity alone.
NaCl is described by the SuperSalt model~\cite{Shen2025SuperSalt} and water by the MACE-OFF23 model~\cite{Kovacs2025MACEOFF}.
Supplementary Fig.~S1 compares single- and double-precision for NaCl.

\section{Results}
\label{sec:results}

\subsection{Stacking-dependent Li migration}
\begin{figure}[t!]
\centering
\includegraphics[width=1\linewidth]{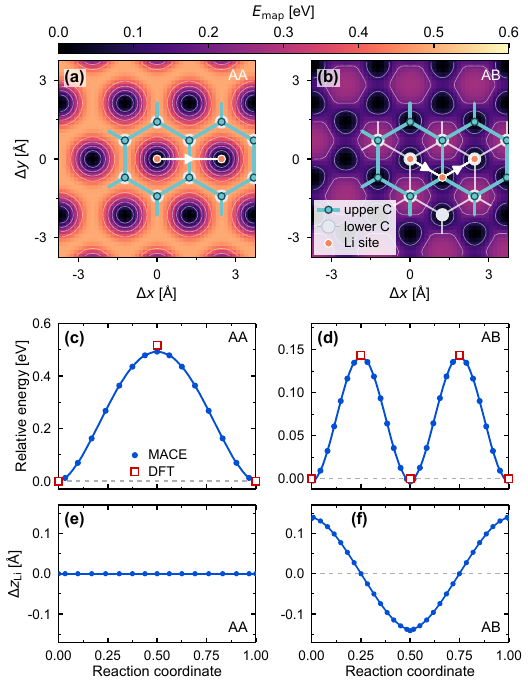}
\caption{\textbf{Stacking-dependent migration of a single Li atom.}
(a,b) Potential energy maps with Li and C in-plane positions fixed and out-of-plane positions relaxed; energies are relative to the initial site (a hexagon center).
Teal and pale networks indicate the upper and lower sheets; orange circles mark Li sites; key in (b).
White points and arrows trace the NEB migration path.
(c,d) MACE NEB energies (blue) and selected DFT single-point energies (red squares).
Each method and stacking is referenced to its own initial-site energy.
The reaction coordinate is the normalized Li path length. 
(e,f) Li out-of-plane coordinate referenced to the gallery mid-plane.}
\label{fig:li_migration}
\end{figure}

The migration barrier of a single Li atom depends strongly on the carbon stacking: it is 0.49~eV in AA-stacked graphite and 0.14~eV in AB-stacked graphite (Fig.~\ref{fig:li_migration}).
We calculate these barriers in periodic Li$_1$C$_{1536}$ supercells with four graphene sheets.
The cell and the in-plane coordinates of the C atoms are fixed, which preserves the stacking, whereas the C atoms relax perpendicular to the sheets.
The sheets can thus relax locally around Li.
In climbing-image nudged elastic band (CI-NEB) calculations~\cite{Henkelman2000}, the Li atom moves freely in all three directions.
Each hop is described by 17 images, including the initial and final configurations, and is converged to a force tolerance of 0.01~eV/\AA.

For the energy maps, the in-plane Li position is sampled on a $49\times49$ grid that extends about $\pm3.7$~\AA\ along both in-plane directions from the initial site.
At each grid point, the in-plane coordinates of the Li and C atoms are fixed, and their out-of-plane coordinates are relaxed to the NEB force tolerance.
The map $E_{\rm map}(\Delta x,\Delta y)$ gives the relaxed energy at each Li position relative to the initial site.

In AA stacking, hexagons of two sheets are aligned, and Li occupies sites midway between opposing hexagon centers.
The energy map has minima at these sites (Fig.~\ref{fig:li_migration}(a)).
The NEB path between neighboring sites is nearly straight and has a barrier of 0.49~eV (Fig.~\ref{fig:li_migration}(c)).
Along this path, Li stays on the gallery mid-plane (Fig.~\ref{fig:li_migration}(e)).

In AB stacking, a hexagon center of one sheet faces a C atom of the other sheet, so the environment is asymmetric across the gallery (Fig.~\ref{fig:li_migration}(b)).
The path connects Li sites that differ in their position relative to the two sheets.
It consists of two laterally deflected hops, each with a barrier of 0.14~eV, separated by an intermediate minimum (Fig.~\ref{fig:li_migration}(d)).
The Li height above the gallery mid-plane changes from about $+0.14$~\AA\ at the initial site to about $-0.14$~\AA\ at the intermediate minimum and is positive again at the final site (Fig.~\ref{fig:li_migration}(f)).
At each site, Li moves away from the sheet whose C atom lies directly opposite and toward the sheet whose hexagon center it occupies.

We test the two barriers against DFT.
For this test, the NEB paths are calculated with the MACE potential in smaller Li$_1$C$_{288}$ cells.
DFT energies are then evaluated at the initial sites and the saddle points of these paths without further relaxation, so the geometries are those of the MACE potential.
Along the MACE migration paths, DFT single-point energies relative to the initial Li site agree with the MACE barriers to about 0.02~eV for the AA hop and reproduce the 0.14~eV barrier for both AB hops (Fig.~\ref{fig:li_migration}(c,d)).
Because the barrier depends so strongly on stacking, the stacking graphite adopts at a given Li loading matters for Li transport (Sec.~\ref{sec:stacking}).
\begin{figure*}[ht!]
\centering
\includegraphics[width=0.9\linewidth]{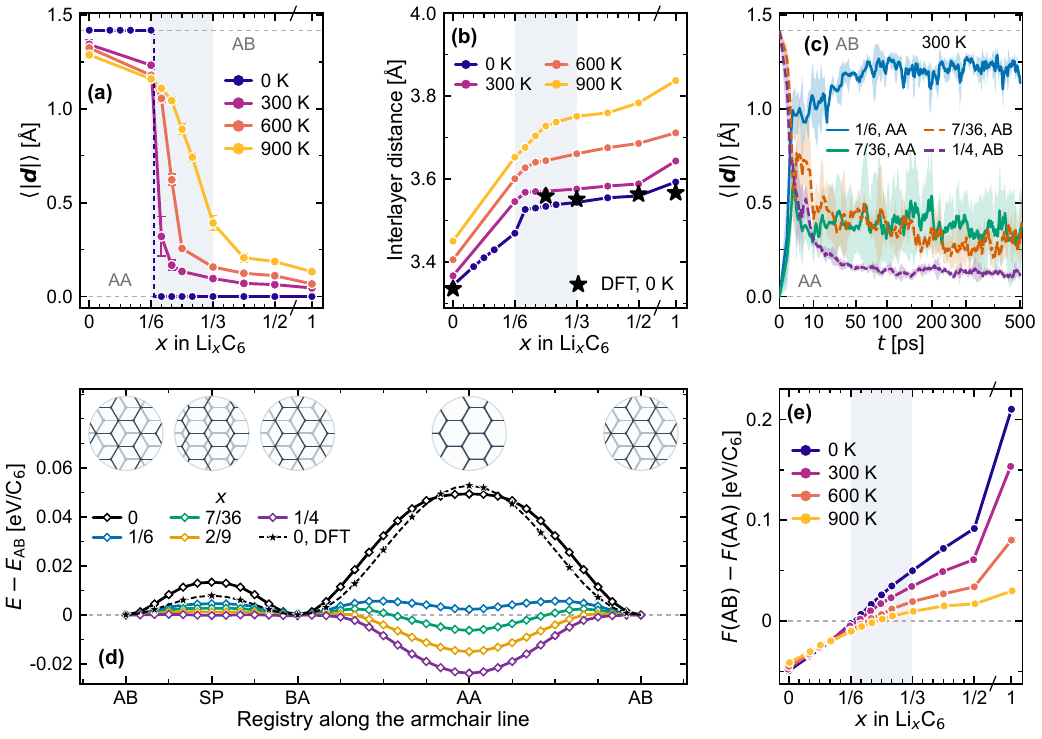}
\caption{\textbf{Li loading switches the graphite stacking from AB to AA.}
(a) Stacking order shift $\langle\vert\bm{d}\vert\rangle$, averaged over the four galleries and from 200~ps to the end of each run.
(b) Interlayer distance. Both are from zero-pressure MD of four-sheet graphite (mean of six runs started from AA and AB; error bars: one standard deviation) and at 0~K (stacking order of lowest energy); stars in (b): DFT with the $k$-point spacing of the training data (Supplementary Note~2).
(c) $\langle\vert\bm{d}\vert\rangle$ at 300~K after starting from AA (solid) or AB (dashed); mean of three runs, band one standard deviation.
(d) 0~K energy along the stacking path for loadings $x$. Top views show each stacking order (translated sheet dark, reference sheet gray); dashed line and stars: DFT for pristine graphite; details in Supplementary Fig.~S3.
(e) $F({\rm AB})-F({\rm AA})$ per C$_6$ from thermodynamic integration; 0~K: energy difference.
Shading in (a, b, and e): $1/6 \leq x \leq 1/3$.
}
\label{fig:li_stacking_shift}
\end{figure*}

\subsection{Li loading and collective layer stacking}
\label{sec:stacking}

Barriers at fixed stacking do not indicate which stacking persists when the sheets can slide.
We therefore simulate four-sheet graphite supercells of 864 C atoms with up to 144 Li atoms, that is, Li$_x$C$_6$ with $0 \leq x \leq 1$.
The Li atoms are distributed equally among the four galleries of the periodic supercell, on randomly chosen sites of the LiC$_6$ pattern (Supplementary Note 2).
The loadings are multiples of $1/36$, which corresponds to one Li atom per gallery.

For each loading and temperature, six runs are performed, three started from AAAA and three from ABAB stacking, each with independent initial velocities.
The stacking order of adjacent sheets is not constrained.
We use GPUMD with a time step of 0.5~fs in the isothermal--isobaric ($NpT$) ensemble at zero pressure.
Stochastic velocity rescaling~\cite{Bussi2007} controls the temperature, and stochastic cell rescaling~\cite{Bernetti2020} lets the three orthorhombic cell lengths fluctuate independently.
The temperatures are 300, 600, and 900~K.
Each run lasts 500~ps.
The stacking and the interlayer distances are sampled every 0.5~ps and averaged over the last 300~ps.

To follow the stacking during a simulation, we need a quantity that distinguishes AA from AB stacking in each gallery.
We use the in-plane displacement $\bm{d}_k$ of sheet $k+1$ relative to sheet $k$, measured from the position in which the two sheets are aligned.
In AA stacking, the atoms of the two sheets lie on top of each other, so $\vert\bm{d}_k\vert=0$.
AB and BA stacking are reached by shifting one sheet by one C--C bond length, $\vert\bm{d}_k\vert \simeq 1.42$~\AA, in opposite directions.

In MD, atomic coordinate differences between neighboring sheets yield unreliable estimates of $\bm{d}_k$ because atoms vibrate and cross periodic boundaries, and lattice vectors fluctuate.
We therefore determine $\bm{d}_k$ from the phase of the structure factor of each sheet.
A graphene sheet is periodic in-plane.
The sum of $\exp(i\bm{b}\cdot\bm{r}_{\parallel})$ over its atoms, with $\bm{b}$ a reciprocal-lattice vector of graphene, therefore has a phase that gives the in-plane position of the sheet as a whole.
This phase is unaffected by boundary crossings, averages over atomic vibrations, and follows the instantaneous cell.
For sheet $k$, we evaluate
\begin{equation}
  S_{kj} =
  \sum_{a\in k}
  \exp\!\left(i\bm{b}_j\cdot\bm{r}_{a\parallel}\right),
  \qquad j=1,2,
\label{eq:str_factor}
\end{equation}
in which $\bm{r}_{a\parallel}$ is the in-plane position of atom $a$, and $\bm{b}_1$ and $\bm{b}_2$ are the in-plane primitive reciprocal-lattice vectors of graphene.

An in-plane translation by $\bm{d}_k$ changes the phase of $S_{kj}$ by $\bm{b}_j\cdot\bm{d}_k$.
The phase difference between neighboring sheets therefore satisfies
\begin{equation}
  \bm{b}_j\cdot\bm{d}_k
  =
  \arg\!\left(S_{k+1,j}S_{kj}^{*}\right)
  \pmod{2\pi},
  \qquad j=1,2.
\end{equation}
In this equation, $\arg$ is the complex phase angle, and the asterisk denotes complex conjugation.
The phase difference is reduced to $(-\pi, \pi]$. Of the lattice-equivalent solutions for $\bm{d}_k$, the shortest vector is taken, which restricts $\bm{d}_k$ to the first Wigner--Seitz cell of the graphene lattice.

The preferred stacking changes from AB to AA as the Li loading increases (Fig.~\ref{fig:li_stacking_shift}(a)).
AB stacking is preferred at low loadings ($x \leq 1/6$).
AA stacking is preferred from $x=7/36$ at 300~K and from $x\approx1/3$ at 900~K.
The change also sharpens on cooling.
At 0~K, the preferred stacking switches abruptly between the neighboring loadings $x=6/36$ and $7/36$, whereas higher temperatures broaden the range of loadings in which AA- and AB-like configurations are both sampled.

The interlayer distance increases with Li loading and temperature (Fig.~\ref{fig:li_stacking_shift}(b)).
It grows monotonically from 3.3~\AA\ at $x = 0$ and 0~K to 3.8~\AA\ at $x = 1$ and 900~K, because Li separates the sheets and the lattice expands thermally.
In AB-stacked graphite, the interlayer distance depends more strongly on the loading than in AA-stacked graphite.
At 300~K, the calculated interlayer distances are 3.37~\AA\ for graphite and 3.64~\AA\ for LiC$_6$, and the measured values are 3.355~\AA~\cite{Dahn1991} and 3.706~\AA~\cite{Guerard1975}.
The simulations thus reproduce the interlayer distance of graphite and underestimate that of LiC$_6$ by 1.7\%.

In the MD simulations, the stacking changes spontaneously, whether the run starts from AA or AB stacking (Fig.~\ref{fig:li_stacking_shift}(c)).
Within about 10~ps, the sheets relax to the stacking configuration favored at the specified Li loading, irrespective of the initial stacking order.

The energy along the stacking path shows how Li changes the barriers between the stackings (Fig.~\ref{fig:li_stacking_shift}(d)).
At 0~K, we translate every second sheet along the armchair direction and sample 13 equally spaced configurations, including the endpoints, along each path AB$\rightarrow$BA and AA$\rightarrow$AB. The saddle-point registry (SP) lies halfway between AB and BA.
At each of them, the in-plane fractional coordinates of the C atoms are fixed.
The out-of-plane C coordinates, the Li positions, and the cell lengths are relaxed at zero stress until the largest force is below 3~meV/\AA.
The energies are averaged over three Li arrangements and given per C$_6$ relative to AB stacking of the same arrangement.

Without Li, the AB$\rightarrow$BA transition through SP has a barrier of 13~meV/C$_6$, whereas the BA$\rightarrow$AB path through AA has a higher barrier of about 50~meV/C$_6$.
Li lowers these barriers.
The AB$\rightarrow$SP$\rightarrow$BA path becomes nearly barrierless, and AA shifts from an energy maximum to the global minimum, lying about 25~meV/C$_6$ below AB at $x=1/4$.
The profile of pristine graphite, with AA as the energy maximum, agrees with reported dispersion-corrected DFT and random-phase-approximation calculations for graphene bilayers~\cite{Lebedeva2011,Zhou2015GSFE}.
Our DFT calculation of the same profile for bulk graphite (stars) shows the same behavior.
The MACE potential reproduces the DFT energy of AA but overestimates the SP barrier by about 0.9~meV per C atom.
These energies refer to collective translations of entire sheets, and do not account for sliding mediated by interlayer dislocations.

At each Li loading, we calculate the Helmholtz free-energy difference $F_{\mathrm{AB}}-F_{\mathrm{AA}}$ by direct thermodynamic integration~\cite{Kastner2005} along an interlayer sliding path from AA to AB stacking.
We sample seven equally spaced registries along this path by shifting every second graphene sheet in the armchair direction by up to one C--C bond length.
At each registry, harmonic springs restrain each sheet's in-plane center of mass, allowing the carbon atoms to relax locally.
After 10~ps of equilibration, we average the restraint forces over 40~ps.
Integrating the mean force along the sliding direction gives the reversible work required to shift the sheets from AA to AB, and hence $\Delta F$ (Supplementary Note~2 and Fig.~S2).
At $x = 0$, AB stacking is more stable than AA stacking by about 50~meV/C$_6$ (Fig.~\ref{fig:li_stacking_shift}(e)).
This difference decreases with increasing loading, and the two stackings are equally stable near $x = 1/6$ at 0 and 300~K and near $x = 1/4$ at 900~K (Supplementary Note~2).
At higher loadings, AA stacking is favored by up to about 200~meV/C$_6$ at 0~K.
For $x > 1/6$, a higher temperature reduces this free-energy difference and thus the driving force for AA stacking.
In the MD runs at 900~K, AA-like configurations become the majority only above $x=5/18$, where the free energy favors the AA registry by about two $k_{\rm B}T$ per simulation-cell gallery (Supplementary Note~2).

We also simulate supercells in which Li occupies only every second gallery, for $1/6 \leq x \leq 1/2$ at 300 and 600~K (Supplementary Fig.~S4).
A filled gallery then contains twice as much Li as in the cells above at the same loading $x$.
The Li-filled galleries adopt AA stacking at all loadings, whereas the empty galleries remain AB-like up to $x=1/3$ and shift toward AA only at $x=5/12$ and $1/2$.
At $x=1/2$, the mean interlayer distance of 3.52~\AA\ equals the value measured for stage~2~\cite{Dahn1991}.
Measured values at intermediate loadings refer to staged material (Supplementary Fig.~S5).
The 500~ps runs of this section locate the stacking change in the simulated cells and do not determine an equilibrium phase boundary.

\subsection{Endpoint free energies and intercalation voltage}
\label{sec:voltage}

For the reaction $\mathrm{C}_6 + \mathrm{Li} \rightarrow \mathrm{LiC}_6$, which transfers one electron per Li atom, the average intercalation voltage is
\begin{equation}
    \bar{V}(T) = -\frac{F_{\mathrm{LiC}_6}(T) - F_{\mathrm{gr}}(T)
    - \mu_{\mathrm{Li}}(T)}{e},
    \label{eq:endpoint_voltage}
\end{equation}
where $F_{\mathrm{LiC}_6}$ and $F_{\mathrm{gr}}$ are the free energies per $\mathrm{C}_6$ unit of AA-stacked $\mathrm{LiC}_6$ and pristine AB-stacked graphite.
The chemical potential $\mu_{\mathrm{Li}}$ is the free energy per atom of fcc Li metal, and $e$ is the elementary charge.
At zero pressure, Helmholtz free energies at the thermally relaxed simulation cell dimensions approximate the Gibbs free energies.
This endpoint voltage equals the average of the equilibrium voltage profile over the full loading range, $\int_0^1 V(x,T)\,dx$.
It therefore does not resolve the individual staging plateaus.

Differences in structure, composition, and bonding among graphite, LiC$_6$, and metallic Li make it difficult to construct a direct thermodynamic integration path between phases.
We therefore calculate the classical Helmholtz free energy of each phase separately by nonequilibrium thermodynamic integration along a Frenkel--Ladd (FL) path~\cite{Frenkel1984,Freitas2016}.
To this end, in each MD run, the system is switched from the MACE potential to an Einstein crystal reference system with an analytically known free energy, then back to the MACE potential.
The simulations are performed using a modified version of the ASE code.
The free energy of each phase is determined from the analytical free energy of the corresponding reference Einstein crystal and the work measured during forward and reverse switching, with a correction for the fixed center-of-mass constraint~\cite{Polson2000}.
For each phase, we perform three independent runs at each temperature from 50 to 400~K.
Substituting the classical free energies into Eq.~\eqref{eq:endpoint_voltage} gives the classical voltage, $\bar{V}^{\text{cl}}(T)$.
Supplementary Note~3 provides the equations, simulation cells, switching protocol, and convergence tests.
Supplementary Table~S1 lists the individual free-energy terms.

Classical MD lacks the zero-point motion and the quantization of the vibrational levels.
To include quantum correction, we calculate harmonic phonons for graphite, LiC$_6$, and fcc Li using the finite-displacement method with MACE forces.
For a mode of angular frequency $\omega$, the quantum correction to the classical harmonic free energy is
\begin{equation}
  \delta F_q(\omega,T)
  = \frac{\hbar\omega}{2}
  + k_{\mathrm{B}}T \ln\!\left[
    \frac{1 - e^{-\hbar\omega/(k_{\mathrm{B}}T)}}
         {\hbar\omega/(k_{\mathrm{B}}T)}
  \right].
  \label{eq:dfq}
\end{equation}
For each phase, we sum Eq.~\eqref{eq:dfq} over the phonon spectrum with the corresponding $q$-point weights and add the result to its classical FL free energy.
With these corrected free energies, Eq.~\eqref{eq:endpoint_voltage} gives the quantum-corrected average intercalation voltage, $\bar{V}^{\mathrm{q}}(T)$.

\begin{figure*}[tbp!]
\centering
\includegraphics[width=\textwidth]{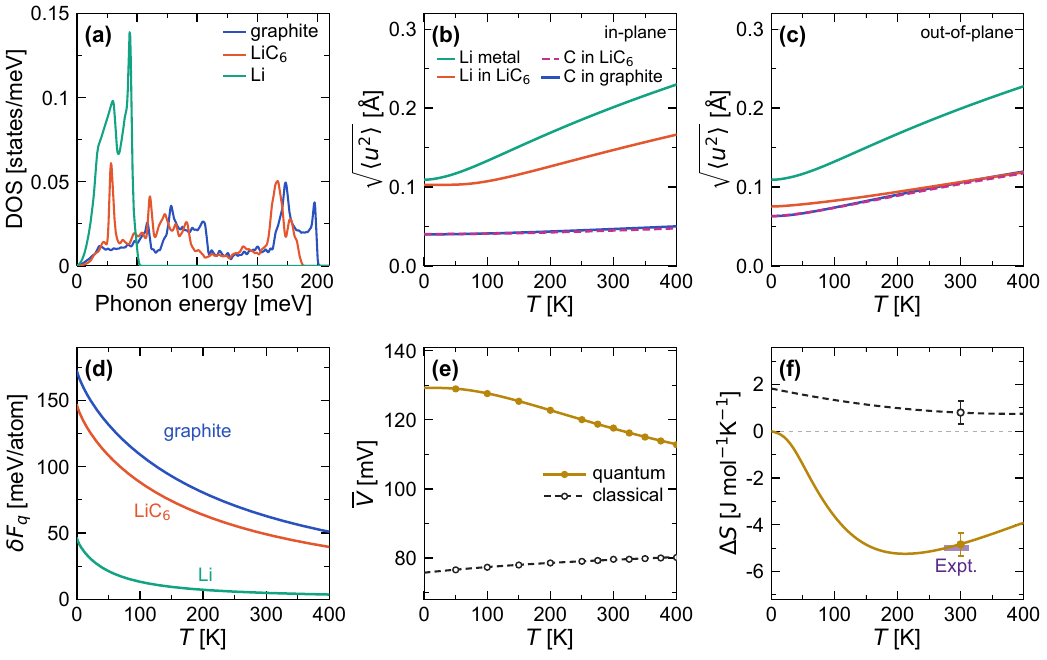}
\caption{\textbf{Vibrations and the graphite--LiC$_6$ endpoint voltage.}
(a) Phonon density of states (DOS) per atom of graphite, LiC$_6$, and Li metal.
(b) In-plane and (c) out-of-plane thermal displacement of Li and C, the root-mean-square value $\sqrt{\langle u^2\rangle}$ per Cartesian direction.
The legend of (b) also applies to (c).
(d) Quantum vibrational correction per atom, $\delta F_q$ of Eq.~\eqref{eq:dfq} summed over the phonon spectrum.
(e) Voltage versus fcc Li, classical and with the quantum vibrational correction. 
Symbols $\circ$ and $\bullet$ are FL results, and lines are harmonic phonons with the classical anharmonic correction. They do not include the anharmonic quantum correction of $-3.3$~mV at 300~K.
(f) Reaction entropy per Li from the lines of (e) and from linear fits of the FL voltages over 250--350~K (symbols).
The label Expt.\ denotes the measured LiC$_{12}$--LiC$_6$ plateau entropy~\cite{Allart2018}. Error bars are propagated standard errors.}
\label{fig:li_voltage}
\end{figure*}
%
The phonon spectra of the graphite and LiC$_{\text{6}}$ phases extend to almost 200~meV, more than seven times $k_{\rm B}T$ at 300~K, whereas the spectrum of Li metal ends near 50~meV (Fig.~\ref{fig:li_voltage}(a)).
The stiff carbon modes are therefore hardly excited at room temperature.
In graphite and LiC$_6$, the root-mean-square displacement of carbon is larger perpendicular than parallel to the sheets, and it increases with temperature (Fig.~\ref{fig:li_voltage}(b,c)).
Its in-plane displacement stays close to its zero-point value.
Out-of-plane bending modes also contribute to the in-plane thermal contraction of graphite~\cite{Mounet2005}.
Li in LiC$_6$ vibrates more strongly in-plane, whereas its out-of-plane vibration amplitude is similar to that of the carbon atoms.
In metallic Li, the displacement increases with temperature in nearly all directions.

Consequently, the per-atom correction in the carbon phases is 3--4 times that in Li metal at 0~K and about ten times that in Li metal at 300~K (Fig.~\ref{fig:li_voltage}(d))~\cite{Ayache1980HeatCapacity,Chase1998}.
The large thermal displacements of Li atoms in the metallic phase enhance the temperature dependence of $\delta F_q$ for the Li reference.
Out-of-plane vibrations in graphite and LiC$_6$ also contribute, but to a lesser extent.
Harmonic phonons give Debye temperatures of about 1280~K for graphite, 1090~K for LiC$_6$, and 440~K for bcc Li. Calorimetric entropy values are 1271, 1067--1093, and 373~K~\cite{Ayache1980HeatCapacity,Chase1998} (Supplementary Note~5).
Classical anharmonicity and thermal expansion lower the calculated values by about 3\% in the carbon phases and by 9\% in Li metal.
Anharmonicity is thus strongest in Li metal.
To assess the effect of anharmonicity on $\bar{V}^{\mathrm{q}}$, we include the anharmonic contribution to the quantum correction only at 300~K, using the stochastic self-consistent harmonic approximation~\cite{Errea2014,Monacelli2021} (Supplementary Note~4 and Table~S2).

In the classical approximation, vibrational entropy raises the voltage from 75.8~mV for the static crystals to $79.6\pm0.2$~mV (Fig.~\ref{fig:li_voltage}(e)).
At 300~K, the harmonic quantum correction adds 39.6~mV to the endpoint voltage (53.5~mV at 0~K), changing it far more than classical vibrations do.
Most of the quantum correction to the voltage comes from the C--C stretching modes above 125~meV (Supplementary Fig.~S8(b)), which are softer in LiC$_6$ than in graphite.
At 300~K, the per-atom corrections for graphite, LiC$_6$, and Li are 62.80, 49.12, and 4.98~meV (Fig.~\ref{fig:li_voltage}(d) and Supplementary Table~S2).
The anharmonic part of the quantum correction removes 3.3~mV, so the quantum vibrational correction is 36.3~mV and the endpoint voltage is 115.9~mV.
The harmonic approximation thus overestimates the quantum correction by about 8\%.
Averages of measured open-circuit voltage curves over the full lithiation range are 155 and 157~mV~\cite{Ecker2015,Ai2020}, and the calorimetric reaction enthalpy corresponds to about 113~mV~\cite{Avdeev1996,Hazrati2014}.
The measured averages are about 40~mV above our calculated $\bar{V}^{\mathrm{q}}$, whereas the calorimetric value at 455~K is close to it.
We note that this numerical proximity is not a direct comparison of reaction free
energies, since the calorimetric value is an enthalpy measured at a
different temperature.
The interval $0<x<0.05$ contributes about 30~mV to the measured averages, which are 131--137~mV over $0.05<x<1$ (Supplementary Note~5).


The voltage slope gives the reaction entropy per mole of Li, $\Delta S = N_{\rm A}e\,d\bar V/dT$, where $N_{\rm A}$ is the Avogadro constant (Fig.~\ref{fig:li_voltage}(f)).
This quantity is the entropy change for forming LiC$_6$ from graphite and metallic Li.
A negative value means the voltage decreases upon heating and that reversible isothermal intercalation releases heat; a positive value means the opposite.
Between 250 and 350~K, the classical voltage rises only slightly, so the classical reaction entropy is small and positive  ($0.8\pm0.5$~J\,mol$^{-1}$K$^{-1}$).
With the quantum vibrational correction, the voltage decreases by $0.050\pm0.005$~mV/K, which corresponds to $-4.8$~J\,mol$^{-1}$K$^{-1}$ and is most negative near 210~K.
The quantum reaction entropy vanishes at 0~K and first decreases with temperature, because the low-energy Li vibrations, which lower it, are excited first.
Above about 150~K, the softened carbon modes also gain entropy and raise it, so the reaction entropy is most negative near 210~K and then approaches the classical value, as in earlier harmonic calculations~\cite{Hazrati2014}.

Measurements also give a negative reaction entropy.
The entropy measured on the LiC$_{12}$--LiC$_6$ voltage plateau, about $-5$~J\,mol$^{-1}$K$^{-1}$~\cite{Allart2018}, has the same sign and a similar magnitude.
However, the plateau entropy and the endpoint reaction entropy are different thermodynamic quantities, so this similarity does not validate the endpoint value.
Using bcc Li, the stable phase of metallic Li at these temperatures~\cite{HutcheonNeeds2019}, as the reference, we obtain a reaction entropy of $-5.5 \pm 0.5$~J\,mol$^{-1}$\, K$^{-1}$ (Supplementary Note~5). For comparison, calorimetric data yield $\approx -7.5$~J\,mol$^{-1}$\,K$^{-1}$ at 298~K~\cite{Ayache1980HeatCapacity,Chase1998}.
The calculated value is less negative, and the host phases and Li metal contribute about equally to the difference (Supplementary Note~5).

Earlier static DFT calculations gave endpoint voltages of 40--290~mV, depending in part on the treatment of dispersion~\cite{Okamoto2014, Hazrati2014, Lenchuk2019}.
For AA-stacked carbon at a fixed interlayer distance of 3.99~\AA, the calculated voltage of the LiC$_{16}$--LiC$_6$ transition ranges from $-0.18$ to 0.50~V among five dispersion treatments~\cite{Radchenko2026}.
The Li-metal reference is the largest source of uncertainty in the calculated voltage.
With the reference functional, the lattice constant of bcc Li is 3.33~\AA\ against a measured 3.49~\AA, and the D3 term contributes $-0.19$~eV per atom to the energy of Li metal (Supplementary Note~5).
The voltage scale may therefore carry a systematic offset larger than the vibrational corrections.
Isotopic substitution has little effect on the calculated voltage (Supplementary Fig.~S10(b)).
The discrepancy between our calculated $\bar{V}$ and the measured ones motivates us to consider the role of defects.
We next examine how lattice defects affect Li insertion and the average voltage between graphite and LiC$_6$.

\subsection{Li at carbon vacancies}
\label{sec:defects}

To quantify the influence of lattice defects on Li intercalation and the average voltage profile, we introduce defects into graphite.
First, one to six Li atoms are inserted into a periodic graphite cell of two sheets (192 C atoms) that contains a single V$_{\text{C}}$.
The defective sheet has a gallery on each side, and the candidate Li sites are the hollow sites within 5.5~\AA\ of the vacancy in both of these galleries.
We add the Li atoms one at a time.
For each added atom, every free candidate site in either gallery is tried, and the arrangement of lowest energy is kept.
The Li atoms thus stay close to the vacancy, on one or both sides of the defective sheet, and do not spread over the cell.
The pristine cell is filled the same way, around the C atom missing in the defective cell.
The insertion energy of the $n$-th Li is $\Delta E_{\rm ins}=E(n)-E(n-1)-\mu_{\rm Li}$, in which $E(n)$ is the energy of the cell with $n$ Li.
A negative value indicates that Li intercalation is energetically more favorable than in bulk fcc Li.

\begin{figure}[tb!]
\centering
\includegraphics[width=\linewidth]{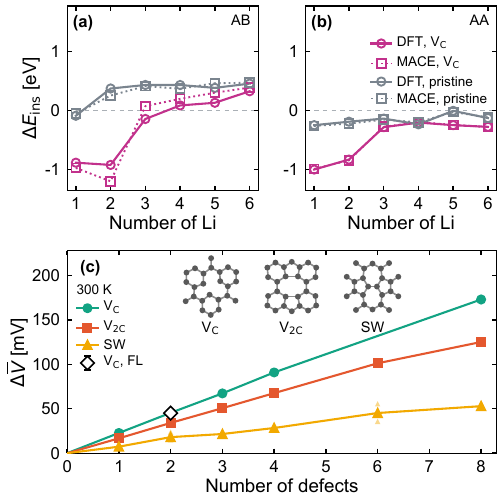}
\caption{\textbf{Carbon monovacancies raise the intercalation voltage.}
(a, b) Insertion energy $\Delta E_{\rm ins}$ of each added Li, relative to fcc Li, in cells of two sheets (192 C atoms, 191 with V$_{\text{C}}$) with and without a V$_{\text{C}}$, for AB (a) and AA (b) stacking.
(c) Shift of the average voltage at 300~K, Eq.~\eqref{eq:dV_vac}, in cells of 720 C sites with one to eight defects.
Pale symbols show single defect arrangements, and lines and bold symbols show their mean (values in Supplementary Table~S4).
FL free energy for two monovacancies, mean of 12 runs (standard error smaller than the symbol).}
\label{fig:li_vacancy_voltage}
\end{figure}

With a monovacancy, the first two Li atoms bind far more strongly than in pristine graphite (Fig.~\ref{fig:li_vacancy_voltage}(a,b)).
In AB-stacked graphite, their DFT insertion energies are $-0.88$ and $-0.92$~eV, against $-0.09$ and $+0.37$~eV without the vacancy.
In AA-stacked graphite, they are $-1.00$ and $-0.83$~eV, against $-0.25$ and $-0.19$~eV.
These two Li atoms sit directly above and below the vacancy, one in each gallery next to the defective sheet.
Li atoms donate electrons that saturate the dangling bonds at defect sites.
From the third Li onward, AB insertion energies are 0.1--0.6~eV below pristine values, whereas AA insertion energies stay within 0.25~eV of the pristine values.
The MACE potential reproduces the AA insertion energies within 35~meV.
It also reproduces the strong binding of the first two Li in the held-out AB cells.
There, the MACE potential binds the second Li 0.28~eV more strongly than DFT and the third Li 0.22~eV more weakly.
%

We repeat the Sec.~\ref{sec:voltage} calculation for AB graphite and AA LiC$_6$ with the V$_{\text{C}}$, V$_{\text{2C}}$, and SW defects.
In AB-stacked graphite, the MACE potential predicts formation energies of 7.6, 7.6, and 5.2~eV for three elementary point defects, namely V$_{\mathrm{C}}$, V$_{\mathrm{2C}}$, and SW, respectively.
These values are close to the reported DFT ranges of 6.5--7.5, 7.0--8.0, and 4.8--5.2~eV~\cite{Ren2025}.
We next examine how each of these three defects affects the Li intercalation voltage.

We introduce one to eight defects into four-layer graphite supercells with 720 carbon sites.
We define the defect concentration as the fraction of pristine carbon sites involved in defect formation, counting one site per V$_{\mathrm{C}}$ (concentrations of 0.14--1.1\%) and two per V$_{\mathrm{2C}}$ or SW  bond rotation (concentrations of 0.28--2.2\% ).
The defects lie at random positions at least 7~\AA\ apart, with three arrangements for each number of defects above one.
The change in the average voltage is
\begin{equation}
 \Delta\bar V=-\frac{\Delta F_{\rm def}-\Delta F_{\rm pristine}}{120\,e},
 \label{eq:dV_vac}
\end{equation}
in which $\Delta F_{\rm def}$ and $\Delta F_{\rm pristine}$ are the free-energy changes from the graphite cell to the LiC$_6$ cell, with and without defects.
Each LiC$_6$ cell contains 120 Li, and the chemical potential of Li metal cancels.
Each free energy is the static energy plus the harmonic free energy with quantum correction at 300~K, from the $\Gamma$-point phonons of the relaxed cell.
For the cell with two monovacancies, the FL and harmonic estimates of the voltage shift agree within 0.5~mV, indicating that anharmonic effects on the shift are small in this case (Supplementary Note~6 and Table~S3).

The average intercalation voltage increases linearly with monovacancy concentration, rising by $\approx16~\text{mV}$ for every 0.1\% increase in the fraction of vacant carbon sites (Fig.~\ref{fig:li_vacancy_voltage}(c)).
Eight monovacancies (1.1\% of the carbon sites) raise the voltage by 173~mV, from 116~mV in pristine graphite to 289~mV.
At a fixed concentration, the vacancy arrangement changes the voltage shift by at most 4\%.
For two monovacancies (0.28\% of the carbon sites), the FL calculations yield a shift of $45.1\pm0.2$~mV, almost equal to the quantum-corrected value.
The voltage increases by 5.9~mV for every 0.1\% of carbon sites in 5--8--5 divacancies and by 2.5~mV for every 0.1\% in SW defects.
Both shifts are smaller than that induced by a monovacancy, even though a divacancy removes two carbon atoms.
Unlike a monovacancy, neither a divacancy nor an SW defect binds an additional Li atom in LiC$_6$.

Carbon vacancies have been reported at the surfaces of spent graphite anodes~\cite{Cheng2024} and in laser-treated graphite electrodes~\cite{Khosla2023}.
Of the three defects examined here, only the monovacancy binds an additional Li atom in LiC$_6$.
This stronger binding suggests that monovacancies may retain more Li during delithiation than divacancies or SW defects, reducing the amount of Li available for subsequent cycles.
All three defects also raise the average intercalation potential of graphite, which, for a given cathode, lowers the average full-cell voltage and the energy delivered per unit charge.

\section{Conclusions}
\label{sec:conclusion}

At 300~K, the quantum vibrational correction raises the average voltage of the graphite anode by about 36~mV.
It comes mainly from C--C stretching modes that are softer in LiC$_6$ than in graphite.
Within the present treatment, harmonic phonons capture the dominant quantum contribution to the endpoint voltage at 300~K. The calculated anharmonic corrections change it by only a few millivolts.

The calculated voltage of pristine graphite, 116~mV, is about 40~mV below measured averages.
The Li-metal reference of the functional is the largest source of uncertainty in the calculated voltage, so we do not assign this difference to a single cause.
Voltage shifts caused by defects do not depend on this reference.
The average voltage rises by about 16~mV for every 0.1\% of vacant carbon sites.
For a given cathode, such a shift lowers the full-cell voltage.
It can be tested by comparing the average equilibrium voltages of graphite electrodes with independently measured defect concentrations.

Li loading also changes the graphene layer stacking order that governs in-plane ion migration.
At fixed AB stacking, a dilute Li atom moves between sites closer to opposite sheets in two steps, each with a 0.14~eV barrier.
At fixed AA stacking, Li stays near the gallery mid-plane and crosses a 0.49~eV barrier.
When the sheets can slide at 300~K, cells with Li in every gallery remain AB-like at $x=1/6$ and become predominantly AA-like by $x=7/36$, and the crossover moves to higher loading on heating.
With Li in every second gallery, the filled galleries favor AA stacking, whereas the empty galleries remain AB-like up to $x=1/3$.
The free energies trace this change to competition between pristine graphite's preference for AB stacking and the stabilization of AA by Li insertion.
Li thus stabilizes the stacking in which a dilute Li atom crosses the higher barrier.

The MACE interfaces for GPUMD and ASE make these simulations affordable.
For lithiated graphite, they run 9 to 30 times faster than the standard ASE calculator, and they work with any MACE model.

\section*{Code availability}
The MACE interfaces for GPUMD and ASE are available at \url{https://github.com/hosseinv93/mace-gpumd-interface} and \url{https://github.com/hosseinv93/mace-ase-gpu}.

\section*{Data availability}
The MACE potential, its DFT training set, the code for each calculation, and the data of all main-text figures are openly available on Zenodo at \url{https://doi.org/10.5281/zenodo.24732523}.

\begin{acknowledgments}
We thank the Aalto Science-IT project and CSC---IT Center for Science, Finland, for providing computational resources.
H.V. acknowledges support from the Deutsche Forschungsgemeinschaft (DFG) under Project No.~561963765.
T.A.-N. acknowledges support from the Research Council of Finland under Grant No.~370057.
A.H. and M.K. acknowledge support from the Research Council of Finland through the Flagship of Advanced Mathematics for Sensing, Imaging and Modelling (Grant No.~358944) and from Foundation PS.
\end{acknowledgments}

\bibliography{main}

@article{ASE2017,
  author = {Hjorth Larsen, Ask and J{\o}rgen Mortensen, Jens and Blomqvist, Jakob and Castelli, Ivano E and Christensen, Rune and Du{\l}ak, Marcin and Friis, Jesper and Groves, Michael N and Hammer, Bj{\o}rk and Hargus, Cory and Hermes, Eric D and Jennings, Paul C and Bjerre Jensen, Peter and Kermode, James and Kitchin, John R and Leonhard Kolsbjerg, Esben and Kubal, Joseph and Kaasbjerg, Kristen and Lysgaard, Steen and Bergmann Maronsson, J{\'{o}}n and Maxson, Tristan and Olsen, Thomas and Pastewka, Lars and Peterson, Andrew and Rostgaard, Carsten and Schi{\o}tz, Jakob and Sch{\"{u}}tt, Ole and Strange, Mikkel and Thygesen, Kristian S and Vegge, Tejs and Vilhelmsen, Lasse and Walter, Michael and Zeng, Zhenhua and Jacobsen, Karsten W},
  title = {The atomic simulation environment---a {Python} library for working with atoms},
  year = {2017},
  journal = {J. Phys.: Condens. Matter},
  volume = {29},
  number = {27},
  pages = {273002},
  doi = {10.1088/1361-648x/aa680e}
}

@article{Asenbauer2020,
  author = {Asenbauer, Jakob and Eisenmann, Tobias and Kuenzel, Matthias and Kazzazi, Arefeh and Chen, Zhen and Bresser, Dominic},
  title = {The success story of graphite as a lithium-ion anode material -- fundamentals, remaining challenges, and recent developments including silicon (oxide) composites},
  year = {2020},
  journal = {Sustain. Energy Fuels},
  volume = {4},
  number = {11},
  pages = {5387--5416},
  doi = {10.1039/d0se00175a}
}

@article{Babar2021,
  author = {Babar, Mohammad and Parks, Holden L and Houchins, Gregory and Viswanathan, Venkatasubramanian},
  title = {An accurate machine learning calculator for the lithium-graphite system},
  year = {2021},
  journal = {J. Phys. Energy},
  volume = {3},
  number = {1},
  pages = {014005},
  doi = {10.1088/2515-7655/abc96f}
}

@inproceedings{Batatia2022,
  author = {Batatia, Ilyes and Kov{\'{a}}cs, D{\'{a}}vid P{\'{e}}ter and Simm, Gregor N. C. and Ortner, Christoph and Cs{\'{a}}nyi, G{\'{a}}bor},
  title = {{MACE}: Higher Order Equivariant Message Passing Neural Networks for Fast and Accurate Force Fields},
  year = {2022},
  booktitle = {Adv. Neural Inf. Process. Syst.},
  volume = {35},
  pages = {11423--11436},
  url = {https://papers.neurips.cc/paper_files/paper/2022/hash/4a36c3c51af11ed9f34615b81edb5bbc-Abstract-Conference.html},
  doi = {10.52202/068431-0830}
}

@article{Blochl1994,
  author = {Bl{\"{o}}chl, P. E.},
  title = {Projector augmented-wave method},
  year = {1994},
  journal = {Phys. Rev. B},
  volume = {50},
  number = {24},
  pages = {17953--17979},
  doi = {10.1103/physrevb.50.17953}
}

@article{Chandesris2019,
  author = {Chandesris, Marion and Caliste, Damien and Jamet, Didier and Pochet, Pascal},
  title = {Thermodynamics and Related Kinetics of Staging in Intercalation Compounds},
  year = {2019},
  journal = {J. Phys. Chem. C},
  volume = {123},
  number = {38},
  pages = {23711--23720},
  doi = {10.1021/acs.jpcc.9b05298}
}

@misc{Cheng2025,
  author = {Cheng, Jianli and Stevenson, James and Agarwal, Garvit and Weber, John and Jacobson, Leif and Leswing, Karl},
  title = {Large-scale atomistic simulations of lithium diffusion in a graphite anode with a machine learning force field},
  year = {2025},
  howpublished = {ChemRxiv},
  note = {Preprint, version 1; posted 8 January 2025},
  doi = {10.26434/chemrxiv-2025-m2g7s}
}

@article{Dahn1991,
  author = {Dahn, J. R.},
  title = {Phase diagram of {Li$_x$C$_6$}},
  year = {1991},
  journal = {Phys. Rev. B},
  volume = {44},
  number = {17},
  pages = {9170--9177},
  doi = {10.1103/physrevb.44.9170}
}

@article{Dresselhaus1981,
  author = {Dresselhaus, M.S. and Dresselhaus, G.},
  title = {Intercalation compounds of graphite},
  year = {1981},
  journal = {Adv. Phys.},
  volume = {30},
  number = {2},
  pages = {139--326},
  doi = {10.1080/00018738100101367}
}

@article{Fujikake2018,
  author = {Fujikake, So and Deringer, Volker L. and Lee, Tae Hoon and Krynski, Marcin and Elliott, Stephen R. and Cs{\'{a}}nyi, G{\'{a}}bor},
  title = {{Gaussian} approximation potential modeling of lithium intercalation in carbon nanostructures},
  year = {2018},
  journal = {J. Chem. Phys.},
  volume = {148},
  number = {24},
  pages = {241714},
  doi = {10.1063/1.5016317}
}

@article{Grimme2010,
  author = {Grimme, Stefan and Antony, Jens and Ehrlich, Stephan and Krieg, Helge},
  title = {A consistent and accurate ab initio parametrization of density functional dispersion correction ({DFT-D}) for the 94 elements {H}-{Pu}},
  year = {2010},
  journal = {J. Chem. Phys.},
  volume = {132},
  number = {15},
  pages = {154104},
  doi = {10.1063/1.3382344}
}

@article{Grimme2011,
  author = {Grimme, Stefan and Ehrlich, Stephan and Goerigk, Lars},
  title = {Effect of the damping function in dispersion corrected density functional theory},
  year = {2011},
  journal = {J. Comput. Chem.},
  volume = {32},
  number = {7},
  pages = {1456--1465},
  doi = {10.1002/jcc.21759}
}

@article{Han2026,
  author = {Han, Jiho and Phillips, George S. and Merryweather, Alice J. and Lim, Juhwan and Schnedermann, Christoph and Jack, Robert L. and Grey, Clare P. and Rao, Akshay},
  title = {Avalanche-like intercalation and intraparticle correlations in graphite},
  year = {2026},
  journal = {Nature},
  volume = {656},
  number = {8127},
  pages = {364--369},
  doi = {10.1038/s41586-026-10862-4}
}

@article{Hazrati2014,
  author = {Hazrati, E. and de Wijs, G. A. and Brocks, G.},
  title = {{Li} intercalation in graphite: A van der {W}aals density-functional study},
  year = {2014},
  journal = {Phys. Rev. B},
  volume = {90},
  number = {15},
  pages = {155448},
  doi = {10.1103/physrevb.90.155448}
}

@article{Henkelman2000,
  author = {Henkelman, Graeme and Uberuaga, Blas P. and J{\'{o}}nsson, Hannes},
  title = {A climbing image nudged elastic band method for finding saddle points and minimum energy paths},
  year = {2000},
  journal = {J. Chem. Phys.},
  volume = {113},
  number = {22},
  pages = {9901--9904},
  doi = {10.1063/1.1329672}
}

@article{Kim2026,
  author = {Kim, Yong Hui and Kim, Ji Hoon and Cho, Seong Chan and Lee, Sang Uck},
  title = {Revealing {Li} Staging Process in Graphite via a Genetic Algorithm Coupled with a Machine-Learning Interatomic Potential},
  year = {2026},
  journal = {ACS Nano},
  volume = {20},
  number = {17},
  pages = {13031--13041},
  doi = {10.1021/acsnano.6c00578}
}

@article{Kovacs2023,
  author = {Kov{\'{a}}cs, D{\'{a}}vid P{\'{e}}ter and Batatia, Ilyes and Arany, Eszter S{\'{a}}ra and Cs{\'{a}}nyi, G{\'{a}}bor},
  title = {Evaluation of the {MACE} force field architecture: From medicinal chemistry to materials science},
  year = {2023},
  journal = {J. Chem. Phys.},
  volume = {159},
  number = {4},
  pages = {044118},
  doi = {10.1063/5.0155322}
}

@article{Kresse1996,
  author = {Kresse, G. and Furthm{\"{u}}ller, J.},
  title = {Efficient iterative schemes for ab initio total-energy calculations using a plane-wave basis set},
  year = {1996},
  journal = {Phys. Rev. B},
  volume = {54},
  number = {16},
  pages = {11169--11186},
  doi = {10.1103/physrevb.54.11169}
}

@article{Krishnan2013,
  author = {Krishnan, Sridevi and Brenet, Gilles and Machado-Charry, Eduardo and Caliste, Damien and Genovese, Luigi and Deutsch, Thierry and Pochet, Pascal},
  title = {Revisiting the domain model for lithium intercalated graphite},
  year = {2013},
  journal = {Appl. Phys. Lett.},
  volume = {103},
  number = {25},
  pages = {251904},
  doi = {10.1063/1.4850877}
}

@article{Lenchuk2019,
  author = {Lenchuk, Olena and Adelhelm, Philipp and Mollenhauer, Doreen},
  title = {Comparative study of density functionals for the description of lithium-graphite intercalation compounds},
  year = {2019},
  journal = {J. Comput. Chem.},
  volume = {40},
  number = {27},
  pages = {2400--2412},
  doi = {10.1002/jcc.26017}
}

@article{Li2019Review,
  author = {Li, Yuqi and Lu, Yaxiang and Adelhelm, Philipp and Titirici, Maria-Magdalena and Hu, Yong-Sheng},
  title = {Intercalation chemistry of graphite: Alkali metal ions and beyond},
  year = {2019},
  journal = {Chem. Soc. Rev.},
  volume = {48},
  number = {17},
  pages = {4655--4687},
  doi = {10.1039/c9cs00162j}
}

@article{LiSu2019,
  author = {Li, Na and Su, Dong},
  title = {In-situ structural characterizations of electrochemical intercalation of graphite compounds},
  year = {2019},
  journal = {Carbon Energy},
  volume = {1},
  number = {2},
  pages = {200--218},
  doi = {10.1002/cey2.21}
}

@article{Okamoto2014,
  author = {Okamoto, Yasuharu},
  title = {Density Functional Theory Calculations of Alkali Metal ({Li}, {Na}, and {K}) Graphite Intercalation Compounds},
  year = {2014},
  journal = {J. Phys. Chem. C},
  volume = {118},
  number = {1},
  pages = {16--19},
  doi = {10.1021/jp4063753}
}

@article{PBE1996,
  author = {Perdew, John P. and Burke, Kieron and Ernzerhof, Matthias},
  title = {Generalized Gradient Approximation Made Simple},
  year = {1996},
  journal = {Phys. Rev. Lett.},
  volume = {77},
  number = {18},
  pages = {3865--3868},
  doi = {10.1103/physrevlett.77.3865}
}

@article{Park2024,
  author = {Park, Heesoo and Wragg, David S. and Koposov, Alexey Y.},
  title = {Replica exchange molecular dynamics for {Li}-intercalation in graphite: A new solution for an old problem},
  year = {2024},
  journal = {Chem. Sci.},
  volume = {15},
  number = {8},
  pages = {2745--2754},
  doi = {10.1039/d3sc06107h}
}

@article{Persson2010Diffusion,
  author = {Persson, Kristin and Sethuraman, Vijay A. and Hardwick, Laurence J. and Hinuma, Yoyo and Meng, Ying Shirley and Van der Ven, Anton and Srinivasan, Venkat and Kostecki, Robert and Ceder, Gerbrand},
  title = {Lithium Diffusion in Graphitic Carbon},
  year = {2010},
  journal = {J. Phys. Chem. Lett.},
  volume = {1},
  number = {8},
  pages = {1176--1180},
  doi = {10.1021/jz100188d}
}

@article{Persson2010Thermo,
  author = {Persson, Kristin and Hinuma, Yoyo and Meng, Ying Shirley and Van der Ven, Anton and Ceder, Gerbrand},
  title = {Thermodynamic and kinetic properties of the {Li}-graphite system from first-principles calculations},
  year = {2010},
  journal = {Phys. Rev. B},
  volume = {82},
  number = {12},
  pages = {125416},
  doi = {10.1103/physrevb.82.125416}
}

@article{Ren2025,
  author = {Ren, Zhaoqi and Shen, Ding and Ji, Yanzhen and Wei, Shuang and Ma, Yonghui and Li, Nuo and Yang, Youzhi and Dong, Wei and Tang, Shuwei},
  title = {Exploring lithium-ion diffusion and electronic properties in defective graphite via molecular dynamics and density functional theory},
  year = {2025},
  journal = {J. Chem. Phys.},
  volume = {163},
  number = {6},
  pages = {064704},
  doi = {10.1063/5.0278278}
}

@article{Takahara2021,
  author = {Takahara, Izumi and Mizoguchi, Teruyasu},
  title = {First principles study on formation and migration energies of sodium and lithium in graphite},
  year = {2021},
  journal = {Phys. Rev. Mater.},
  volume = {5},
  number = {8},
  pages = {085401},
  doi = {10.1103/physrevmaterials.5.085401}
}

@article{Thinius2014,
  author = {Thinius, Sascha and Islam, Mazharul M. and Heitjans, Paul and Bredow, Thomas},
  title = {Theoretical Study of {Li} Migration in Lithium--Graphite Intercalation Compounds with Dispersion-Corrected {DFT} Methods},
  year = {2014},
  journal = {J. Phys. Chem. C},
  volume = {118},
  number = {5},
  pages = {2273--2280},
  doi = {10.1021/jp408945j}
}

@article{Wang2026,
  author = {Wang, Liqi and Gong, Xuhe and Li, Zicun and Xiao, Ruijuan and Li, Hong},
  title = {Tracing the Staging Dynamics and {Li}$^+$ Kinetics in Graphite Anodes via Automated Continuous (De)Lithiation Simulation},
  year = {2026},
  journal = {ACS Appl. Energy Mater.},
  volume = {9},
  number = {17},
  pages = {11989--12010},
  doi = {10.1021/acsaem.6c02065}
}

@article{Yang2023,
  author = {Yang, Po-Yu and Chiang, Yu-Hsuan and Pao, Chun-Wei and Chang, Chien-Cheng},
  title = {Hybrid Machine Learning-Enabled Potential Energy Model for Atomistic Simulation of Lithium Intercalation into Graphite from Plating to Overlithiation},
  year = {2023},
  journal = {J. Chem. Theory Comput.},
  volume = {19},
  number = {14},
  pages = {4533--4545},
  doi = {10.1021/acs.jctc.3c00050}
}

@article{Thompson2022,
  author = {Thompson, Aidan P. and Aktulga, H. Metin and Berger, Richard and Bolintineanu, Dan S. and Brown, W. Michael and Crozier, Paul S. and {in 't Veld}, Pieter J. and Kohlmeyer, Axel and Moore, Stan G. and Nguyen, Trung Dac and Shan, Ray and Stevens, Mark J. and Tranchida, Julien and Trott, Christian and Plimpton, Steven J.},
  title = {{LAMMPS}---a flexible simulation tool for particle-based materials modeling at the atomic, meso, and continuum scales},
  journal = {Comput. Phys. Commun.},
  volume = {271},
  pages = {108171},
  year = {2022},
  doi = {10.1016/j.cpc.2021.108171}
}

@article{Fan2017,
 author={Fan, Zheyong and Chen, Wei and Vierimaa, Ville and Harju, Ari},
 title={Efficient molecular dynamics simulations with many-body potentials on graphics processing units},
 journal={Comput. Phys. Commun.}, volume={218}, pages={10--16}, year={2017},
 doi={10.1016/j.cpc.2017.05.003}
}

@article{Batatia2025Foundation,
 author={Batatia, Ilyes and Benner, Philipp and Chiang, Yuan and Elena, Alin M. and others},
 title={A foundation model for atomistic materials chemistry},
 journal={J. Chem. Phys.}, volume={163}, pages={184110}, year={2025},
 doi={10.1063/5.0297006}
}

@article{Kastner2005,
  author = {K{\"{a}}stner, Johannes and Thiel, Walter},
  title = {Bridging the gap between thermodynamic integration and umbrella sampling provides a novel analysis method: ``{U}mbrella integration''},
  year = {2005},
  journal = {J. Chem. Phys.},
  volume = {123},
  number = {14},
  pages = {144104},
  doi = {10.1063/1.2052648}
}

@article{Bussi2007,
  author = {Bussi, Giovanni and Donadio, Davide and Parrinello, Michele},
  title = {Canonical sampling through velocity rescaling},
  year = {2007},
  journal = {J. Chem. Phys.},
  volume = {126},
  number = {1},
  pages = {014101},
  doi = {10.1063/1.2408420}
}

@article{Bernetti2020,
  author = {Bernetti, Mattia and Bussi, Giovanni},
  title = {Pressure control using stochastic cell rescaling},
  year = {2020},
  journal = {J. Chem. Phys.},
  volume = {153},
  number = {11},
  pages = {114107},
  doi = {10.1063/5.0020514}
}

@article{Freitas2016,
 author = {Freitas, Rodrigo and Asta, Mark and de Koning, Maurice},
 title = {Nonequilibrium free-energy calculation of solids using {LAMMPS}},
 journal = {Comput. Mater. Sci.},
 volume = {112}, pages = {333--341}, year = {2016},
 doi = {10.1016/j.commatsci.2015.10.050}
}

@article{Allart2018,
 author = {Allart, David and Montaru, Maxime and Gualous, Hamid},
 title = {Model of Lithium Intercalation into Graphite by Potentiometric Analysis with Equilibrium and Entropy Change Curves of Graphite Electrode},
 journal = {J. Electrochem. Soc.},
 volume = {165}, number = {2}, pages = {A380--A387}, year = {2018},
 doi = {10.1149/2.1251802jes}
}

@article{TorchSim2025,
 author = {Cohen, Orion and Riebesell, Janosh and Goodall, Rhys and Kolluru, Adeesh and Falletta, Stefano and Krause, Joseph and Colindres, Jorge and Ceder, Gerbrand and Gangan, Abhijeet S.},
 title = {{TorchSim}: An efficient atomistic simulation engine in {PyTorch}},
 journal = {AI Sci.}, volume = {1}, number = {2}, pages = {025003}, year = {2025},
 doi = {10.1088/3050-287X/ae1799}
}

@misc{nvalchemiops,
  author       = {{NVIDIA}},
  title        = {{NVIDIA ALCHEMI Toolkit-Ops: GPU-accelerated batched primitives for atomistic simulation}},
  year         = {2026},
  note         = {Version 0.5.0, Apache-2.0 license},
  howpublished = {\url{https://github.com/NVIDIA/nvalchemi-toolkit-ops}}
}

@misc{Macklin2022Warp,
  author       = {Macklin, Miles},
  title        = {{Warp}: {A} high-performance {Python} framework for {GPU} simulation and graphics},
  year         = {2022},
  month        = mar,
  note         = {{NVIDIA} GPU Technology Conference (GTC)},
  howpublished = {\url{https://github.com/NVIDIA/warp}}
}

@misc{cuEquivariance,
  author       = {{NVIDIA}},
  title        = {{cuEquivariance: a library of CUDA kernels for equivariant neural networks}},
  year         = {2026},
  note         = {Version 0.8.1, Apache-2.0 license},
  howpublished = {\url{https://github.com/NVIDIA/cuEquivariance}}
}

@article{Ohzuku1993,
  title   = {Formation of Lithium-Graphite Intercalation Compounds in Nonaqueous Electrolytes and Their Application as a Negative Electrode for a Lithium Ion (Shuttlecock) Cell},
  author  = {Ohzuku, Tsutomu and Iwakoshi, Yasunobu and Sawai, Keijiro},
  journal = {J. Electrochem. Soc.},
  volume  = {140},
  number  = {9},
  pages   = {2490--2498},
  year    = {1993},
  doi     = {10.1149/1.2220849}
}

@article{Avdeev1996,
  title   = {Intercalation reactions and carbide formation in graphite-lithium system},
  author  = {Avdeev, V. V. and Savchenkova, A. P. and Monyakina, L. A. and Nikol'skaya, I. V. and Khvostov, A. V.},
  journal = {J. Phys. Chem. Solids},
  volume  = {57},
  number  = {6--8},
  pages   = {947--949},
  year    = {1996},
  doi     = {10.1016/0022-3697(95)00380-0}
}

@article{Ecker2015,
  title   = {Parameterization of a Physico-Chemical Model of a Lithium-Ion Battery: {I}. {D}etermination of Parameters},
  author  = {Ecker, Madeleine and Tran, Thi Kim Dung and Dechent, Philipp and K{\"a}bitz, Stefan and Warnecke, Alexander and Sauer, Dirk Uwe},
  journal = {J. Electrochem. Soc.},
  volume  = {162},
  number  = {9},
  pages   = {A1836--A1848},
  year    = {2015},
  doi     = {10.1149/2.0551509jes}
}

@article{Ai2020,
  title   = {Electrochemical Thermal-Mechanical Modelling of Stress Inhomogeneity in Lithium-Ion Pouch Cells},
  author  = {Ai, Weilong and Kraft, Ludwig and Sturm, Johannes and Jossen, Andreas and Wu, Billy},
  journal = {J. Electrochem. Soc.},
  volume  = {167},
  number  = {1},
  pages   = {013512},
  year    = {2020},
  doi     = {10.1149/2.0122001JES}
}

@article{Errea2014,
  title   = {Anharmonic free energies and phonon dispersions from the stochastic self-consistent harmonic approximation: Application to platinum and palladium hydrides},
  author  = {Errea, Ion and Calandra, Matteo and Mauri, Francesco},
  journal = {Phys. Rev. B},
  volume  = {89},
  pages   = {064302},
  year    = {2014},
  doi     = {10.1103/PhysRevB.89.064302}
}

@article{Monacelli2021,
  title   = {The stochastic self-consistent harmonic approximation: Calculating vibrational properties of materials with full quantum anharmonic effects},
  author  = {Monacelli, Lorenzo and Bianco, Raffaello and Cherubini, Marco and Calandra, Matteo and Errea, Ion and Mauri, Francesco},
  journal = {J. Phys.: Condens. Matter},
  volume  = {33},
  pages   = {363001},
  year    = {2021},
  doi     = {10.1088/1361-648X/ac066b}
}

@article{HutcheonNeeds2019,
  author = {Hutcheon, Michael and Needs, Richard J.},
  title = {Structural and vibrational properties of lithium under ambient conditions within density functional theory},
  journal = {Phys. Rev. B},
  volume = {99},
  pages = {014111},
  year = {2019},
  doi = {10.1103/PhysRevB.99.014111}
}

@article{Lebedeva2011,
  author = {Lebedeva, Irina V. and Knizhnik, Andrey A. and Popov, Andrey M. and Lozovik, Yurii E. and Potapkin, Boris V.},
  title = {Interlayer interaction and relative vibrations of bilayer graphene},
  journal = {Phys. Chem. Chem. Phys.},
  volume = {13},
  number = {13},
  pages = {5687--5695},
  year = {2011},
  doi = {10.1039/c0cp02614j}
}

@article{Zhou2015GSFE,
  author = {Zhou, Songsong and Han, Jian and Dai, Shuyang and Sun, Jianwei and Srolovitz, David J.},
  title = {van der {W}aals bilayer energetics: Generalized stacking-fault energy of graphene, boron nitride, and graphene/boron nitride bilayers},
  journal = {Phys. Rev. B},
  volume = {92},
  number = {15},
  pages = {155438},
  year = {2015},
  doi = {10.1103/PhysRevB.92.155438}
}

@article{Weng2023,
  author = {Weng, Suting and Wu, Siyuan and Liu, Zepeng and Yang, Gaojing and Liu, Xiaozhi and Zhang, Xiao and Zhang, Chu and Liu, Qiuyan and Huang, Yao and Li, Yejing and Ate{\c s}, Mehmet N. and Su, Dong and Gu, Lin and Li, Hong and Chen, Liquan and Xiao, Ruijuan and Wang, Zhaoxiang and Wang, Xuefeng},
  title = {Localized-domains staging structure and evolution in lithiated graphite},
  journal = {Carbon Energy},
  year = {2023},
  volume = {5},
  number = {1},
  pages = {e224},
  doi = {10.1002/cey2.224}
}

@article{Astles2024,
  author = {Astles, Thomas and McHugh, James G. and Zhang, Rui and Guo, Qian and Howe, Madeleine and Wu, Zefei and Indykiewicz, Kornelia and Summerfield, Alex and Goodwin, Zachary A. H. and Slizovskiy, Sergey and Domaretskiy, Daniil and Geim, Andre K. and Falko, Vladimir and Grigorieva, Irina V.},
  title = {In-plane staging in lithium-ion intercalation of bilayer graphene},
  journal = {Nat. Commun.},
  year = {2024},
  volume = {15},
  pages = {6933},
  doi = {10.1038/s41467-024-51196-x}
}

@article{Reynier2003,
  author = {Reynier, Y. and Yazami, R. and Fultz, B.},
  title = {The entropy and enthalpy of lithium intercalation into graphite},
  journal = {J. Power Sources},
  year = {2003},
  volume = {119--121},
  pages = {850--855},
  doi = {10.1016/S0378-7753(03)00285-4}
}

@article{Reynier2004,
  author = {Reynier, Y. F. and Yazami, R. and Fultz, B.},
  title = {Thermodynamics of Lithium Intercalation into Graphites and Disordered Carbons},
  journal = {J. Electrochem. Soc.},
  year = {2004},
  volume = {151},
  number = {3},
  pages = {A422--A426},
  doi = {10.1149/1.1646152}
}

@article{Haruyama2021,
  author = {Haruyama, Jun and Takagi, Shigeharu and Shimoda, Keiji and Watanabe, Iwao and Sodeyama, Keitaro and Ikeshoji, Tamio and Otani, Minoru},
  title = {Thermodynamic Analysis of {Li}-Intercalated Graphite by First-Principles Calculations with Vibrational and Configurational Contributions},
  journal = {J. Phys. Chem. C},
  year = {2021},
  volume = {125},
  number = {51},
  pages = {27891--27900},
  doi = {10.1021/acs.jpcc.1c08992}
}

@article{Frenkel1984,
 author = {Frenkel, Daan and Ladd, Anthony J. C.},
 title = {New {Monte Carlo} method to compute the free energy of arbitrary solids. {Application} to the fcc and hcp phases of hard spheres},
 journal = {J. Chem. Phys.},
 volume = {81}, number = {7}, pages = {3188--3193}, year = {1984},
 doi = {10.1063/1.448024}
}

@article{Polson2000,
 author = {Polson, James M. and Trizac, Emmanuel and Pronk, Sander and Frenkel, Daan},
 title = {Finite-size corrections to the free energies of crystalline solids},
 journal = {J. Chem. Phys.},
 volume = {112}, number = {12}, pages = {5339--5342}, year = {2000},
 doi = {10.1063/1.481102}
}

@article{Guerard1975,
  author  = {Gu{\'e}rard, D. and H{\'e}rold, A.},
  title   = {Intercalation of lithium into graphite and other carbons},
  journal = {Carbon},
  year    = {1975},
  volume  = {13},
  number  = {4},
  pages   = {337--345},
  doi     = {10.1016/0008-6223(75)90040-8}
}

@article{Ayache1980HeatCapacity,
  author = {Ayache, C. and Bonjour, E. and Lagnier, R. and Fischer, J. E.},
  title = {Specific heat of {LiC$_6$} from 4--300 {K}},
  journal = {Physica B+C},
  year = {1980}, volume = {99}, pages = {547--550},
  doi = {10.1016/0378-4363(80)90294-6}
}

@book{Chase1998,
  author    = {Chase, Jr., M. W.},
  title     = {{NIST-JANAF} Thermochemical Tables},
  edition   = {4th},
  series    = {J. Phys. Chem. Ref. Data, Monograph 9},
  publisher = {American Institute of Physics},
  address   = {Woodbury, NY},
  year      = {1998}
}

@article{Xu2025GPUMD4,
  title   = {{GPUMD} 4.0: A high-performance molecular dynamics package for versatile materials simulations with machine-learned potentials},
  author  = {Xu, Ke and Bu, Hekai and Pan, Shuning and Lindgren, Eric and Wu, Yongchao and Wang, Yong and Liu, Jiahui and Song, Keke and Xu, Bin and Li, Yifan and Hainer, Tobias and Svensson, Lucas and Wiktor, Julia and Zhao, Rui and Huang, Hongfu and Qian, Cheng and Zhang, Shuo and Zeng, Zezhu and Zhang, Bohan and Tang, Benrui and Xiao, Yang and Yan, Zihan and Shi, Jiuyang and Liang, Zhixin and Wang, Junjie and Liang, Ting and Cao, Shuo and Wang, Yanzhou and Ying, Penghua and Xu, Nan and Chen, Chengbing and Zhang, Yuwen and Chen, Zherui and Wu, Xin and Jiang, Wenwu and Berger, Esme and Li, Yanlong and Chen, Shunda and Gabourie, Alexander J. and Dong, Haikuan and Xiong, Shiyun and Wei, Ning and Chen, Yue and Xu, Jianbin and Ding, Feng and Sun, Zhimei and Ala-Nissila, Tapio and Harju, Ari and Zheng, Jincheng and Guan, Pengfei and Erhart, Paul and Sun, Jian and Ouyang, Wengen and Su, Yanjing and Fan, Zheyong},
  journal = {Mater. Genome Eng. Adv.},
  volume  = {3},
  pages   = {e70028},
  year    = {2025},
  doi     = {10.1002/mgea.70028}
}

@article{Panosetti2021,
  author = {Panosetti, Chiara and Anni{\'e}s, Simon B. and Grosu, Cristina and Seidlmayer, Stefan and Scheurer, Christoph},
  title = {{DFTB} Modeling of Lithium-Intercalated Graphite with Machine-Learned Repulsive Potential},
  journal = {J. Phys. Chem. A},
  volume = {125},
  number = {2},
  pages = {691--699},
  year = {2021},
  doi = {10.1021/acs.jpca.0c09388}
}

@article{Annies2021,
  author = {Anni{\'e}s, Simon and Panosetti, Chiara and Voronenko, Maria and Mauth, Dario and Rahe, Christiane and Scheurer, Christoph},
  title = {Accessing Structural, Electronic, Transport and Mesoscale Properties of {Li}-{GICs} via a Complete {DFTB} Model with Machine-Learned Repulsion Potential},
  journal = {Materials},
  volume = {14},
  number = {21},
  pages = {6633},
  year = {2021},
  doi = {10.3390/ma14216633}
}

@article{Moreh1991prb,
  title = {Effective and {Debye} temperatures of alkali-metal atoms in graphite intercalation compounds},
  author = {Moreh, R. and Shnieg, N. and Zabel, H.},
  journal = {Phys. Rev. B},
  volume = {44},
  issue = {3},
  pages = {1311--1317},
  numpages = {0},
  year = {1991},
  month = {Jul},
  publisher = {American Physical Society},
  doi = {10.1103/PhysRevB.44.1311},
  url = {https://link.aps.org/doi/10.1103/PhysRevB.44.1311}
}

@article{jamnuch2023electronic,
  title={Electronic signatures of {Lorentzian} dynamics and charge fluctuations in lithiated graphite structures},
  author={Jamnuch, Sasawat and Pascal, Tod A},
  journal={Nat. Commun.},
  volume={14},
  number={1},
  pages={2291},
  year={2023},
  publisher={Nature Publishing Group UK, London},
  doi={10.1038/s41467-023-37857-3}
}

@article{Shen2025SuperSalt,
  author = {Shen, Chen and Attarian, Siamak and Zhang, Yixuan and Zhang, Hongbin and Asta, Mark and Szlufarska, Izabela and Morgan, Dane},
  title = {{SuperSalt}: Equivariant neural network force fields for multicomponent molten salts system},
  year = {2025},
  journal = {Nat. Commun.},
  volume = {16},
  pages = {7280},
  doi = {10.1038/s41467-025-62450-1}
}

@article{Kovacs2025MACEOFF,
  author = {Kov{\'{a}}cs, D{\'{a}}vid P{\'{e}}ter and Moore, J. Harry and Browning, Nicholas J. and Batatia, Ilyes and Horton, Joshua T. and Pu, Yixuan and Kapil, Venkat and Witt, William C. and Magd{\u{a}}u, Ioan-Bogdan and Cole, Daniel J. and Cs{\'{a}}nyi, G{\'{a}}bor},
  title = {{MACE-OFF}: Short-Range Transferable Machine Learning Force Fields for Organic Molecules},
  year = {2025},
  journal = {J. Am. Chem. Soc.},
  volume = {147},
  number = {21},
  pages = {17598--17611},
  doi = {10.1021/jacs.4c07099}
}

@misc{maceGPUMDinterface,
  author       = {Vahid, Hossein},
  title        = {mace-gpumd-interface: {MACE} potentials in {GPUMD} on one {GPU}},
  year         = {2026},
  howpublished = {\url{https://github.com/hosseinv93/mace-gpumd-interface}}
}

@misc{maceASEgpu,
  author       = {Vahid, Hossein},
  title        = {mace-ase-gpu: {GPU}-resident {MACE} calculator and molecular dynamics for {ASE}},
  year         = {2026},
  howpublished = {\url{https://github.com/hosseinv93/mace-ase-gpu}}
}

@article{Mounet2005,
  author = {Mounet, Nicolas and Marzari, Nicola},
  title = {First-principles determination of the structural, vibrational and thermodynamic properties of diamond, graphite, and derivatives},
  journal = {Phys. Rev. B},
  year = {2005},
  volume = {71},
  pages = {205214},
  doi = {10.1103/PhysRevB.71.205214}
}

@article{Cheng2024,
  author  = {Cheng, Zhiheng and Luo, Zhiling and Zhang, Hao and
             Zhang, Wuxing and Gao, Wang and Zhang, Yang and Qie, Long and
             Yao, Yonggang and Huang, Yunhui and Fu, Kun Kelvin},
  title   = {Targeted regeneration and upcycling of spent graphite by
             defect-driven tin nucleation},
  journal = {Carbon Energy},
  year    = {2024},
  volume  = {6},
  number  = {4},
  pages   = {e395},
  doi     = {10.1002/cey2.395}
}

@article{Khosla2023,
  author  = {Khosla, Nayna and Narayan, Jagdish and Narayan, Roger and
             Sun, Xiao-Guang and Paranthaman, Mariappan Parans},
  title   = {Microstructure and defect engineering of graphite anodes by
             pulsed laser annealing for enhanced performance of
             lithium-ion batteries},
  journal = {Carbon},
  year    = {2023},
  volume  = {205},
  pages   = {214--225},
  doi     = {10.1016/j.carbon.2023.01.009}
}

@article{Radchenko2026,
  author = {Radchenko, Ihor and Malyi, Oleksandr I.},
  title = {Rational design principles for {Na}- and {Li}-ion carbon anodes from interlayer spacing control},
  year = {2026},
  journal = {PRX Energy},
  volume = {5},
  number = {2},
  pages = {023010},
  doi = {10.1103/g52s-znhz}
}
\end{document}